\documentclass[journal]{IEEEtran}
\IEEEoverridecommandlockouts
\usepackage[noadjust]{cite}

\usepackage{amsmath,amssymb,amsfonts}
\usepackage{amsthm}
\usepackage{enumitem}
\usepackage{graphicx}
\usepackage{textcomp}
\usepackage{xcolor}
\definecolor{urlblue}{RGB}{25,66,142}
\usepackage[colorlinks,citecolor=blue,linkcolor=blue,urlcolor=urlblue]{hyperref}
\usepackage{booktabs}
\usepackage{cases}
\allowdisplaybreaks[4]
\usepackage{siunitx}
\usepackage{upgreek}
\usepackage{stfloats}
\usepackage{balance}
\usepackage{orcidlink}
\usepackage{upgreek}
\usepackage{physics}
\usepackage{acronym}
\usepackage{algorithm,algorithmic}

\theoremstyle{remark}
\newtheorem{theorem}{Theorem}

\newtheorem{remark}{Remark}

\newcommand{\Mt}{M_{\mathrm{t}}}
\newcommand{\Mr}{M_{\mathrm{r}}}

\newcommand{\Y}{\boldsymbol{\mathsf{Y}}}
\newcommand{\X}{\boldsymbol{\mathsf{X}}}
\newcommand{\Z}{\boldsymbol{\mathsf{Z}}}
\newcommand{\PhiX}{\boldsymbol{\Phi}_{\X}}

\renewcommand{\a}{\boldsymbol{v}}
\newcommand{\ar}{\a_{\mathrm{r}}}
\newcommand{\at}{\a_{\mathrm{t}}}
\newcommand{\y}{\boldsymbol{\mathsf{y}}}
\newcommand{\boldmu}{\boldsymbol{\upmu}}
\newcommand{\ud}{\boldsymbol{u}}
\renewcommand{\u}{\boldsymbol{\mathsf{u}}}

\newcommand{\h}{\mathsf{h}}
\newcommand{\s}{\mathsf{s}}
\renewcommand{\r}{\mathsf{r}}
\newcommand{\sth}{s_0}

\newcommand{\varh}{\sigma_\h^2}
\newcommand{\Pfa}{\mathcal{P}_{\mathrm{fa}}}
\newcommand{\Pd}{\mathcal{P}_{\mathrm{d}}}
\newcommand{\Pdavg}{\overline{\mathcal{P}}_{\mathrm{d}}}
\newcommand{\pt}{p_{\mathrm{t}}}
\newcommand{\PX}{\mathbb{P}_{\X}}
\newcommand{\Ps}{\mathbb{P}_{\s}}
\newcommand{\Psopt}{\mathbb{P}_{\s}^\star}

\newcommand{\herm}{\mathsf{H}}

\renewcommand{\vec}{\operatorname{vec}}
\renewcommand{\eqref}[1]{\textcolor{blue}{(\ref{#1})}}

\begin{document}

\title{Optimal Stochastic Waveform for MIMO Detection}

\author{
	\IEEEauthorblockN{Zi-Jie Wang$^{\orcidlink{0009-0009-6702-1811}}$}
	\thanks{Zi-Jie Wang is with the Department of Electrical and Computer Engineering, National University of Singapore, Singapore 117583 (e-mail: zijie.wang@u.nus.edu).}
}

\maketitle

\begin{abstract}
Unlike conventional radar systems, where a deterministic waveform is typically designed and repeatedly transmitted, future sensing systems are expected to employ stochastic waveforms to enable integrated sensing and communications. Motivated by this, we investigate the optimal stochastic waveform for MIMO detection, aiming to maximize the waveform-averaged target detection probability under average power constraints. We prove that the optimal transmit covariance matrix necessarily exhibits a unique rank-one spatial structure aligned with the steering vector in target direction; the optimal power distribution is uniquely characterized by either a single mass point or an on-off distribution with two mass points, depending on the false-alarm requirement and power budget. Furthermore, the optimal waveform retains freedom in its temporal direction, which can be exploited to convey communication information without compromising its detection optimality.
\end{abstract}

\begin{IEEEkeywords}
	MIMO Detection, Waveform Design.
\end{IEEEkeywords}

\maketitle

\section{Introduction}

\IEEEPARstart{D}{esigning} optimal waveforms based on estimation- and detection-theoretic metrics in MIMO sensing system is a key focus in signal processing community. Conventional radar waveform design typically focuses on optimizing a deterministic waveform that is subsequently reused for sensing (e.g., see \cite{MIMO-Radar-waveform}). However, emerging integrated sensing and communications (ISAC) systems \cite{FanLiu6G} motivate the use of stochastic transmit waveforms \cite{sensing_with_communication_signals_JSAC}, whose randomness can carry communication information while its realization, once known at the sensing receiver, simultaneously supports sensing functionalities through radar-like principles \cite{signal_processing_technique_ISAC}.

 Unlike deterministic waveform design, the sensing performance of a random waveform generally varies across different realizations. Consequently, optimizing only the statistics (e.g., the statistical covariance matrix \cite{CRB_hua}) may fail to faithfully capture the achievable sensing performance, motivating a distribution-level characterization of the transmitted waveform. This naturally raises a fundamental question: 
 \begin{quote}
 	\emph{What statistical properties should a random waveform possess for optimal sensing performance?}
 \end{quote}
 Related studies have investigated optimal stochastic signaling under estimation-theoretic criteria. Specifically, in \cite{Xiong_TIT}, the authors prove that the sample correlation matrix of the transmit waveform must attain a deterministic trace, in order to achieve the minimal Miller-Chang-type Cram\'{e}r-Rao bound (CRB) \cite{Miller1978MCRB}. Following this framework, \cite{wang_2026_TIT} derived a closed-form characterization of the optimal waveform distribution for sensing channel estimation, featuring water-filling-like power allocation and uniform sampling over the complex Stiefel manifold, which minimizes the average channel estimation minimum mean-square error (MMSE).

When it comes to detection-centric waveform design, existing studies have optimized deterministic transmit waveforms using information-theoretic surrogates, such as the relative entropy between the received signal distributions under the target-present and target-absent hypotheses \cite{Tang_TSP_2015}. Moreover, the work  \cite{DTC_Rate_ISAC_TWC} studies target detection using superimposed sensing and communication signal components in ISAC systems, with emphasis on power allocation and detection-rate tradeoff optimization. Although the randomness of communication signals is considered, their probability distributions are typically prescribed (as Gaussian) rather than optimized. In contrast, the detection-optimal probability distribution of a unified and random waveform remains to be explicitly characterized. 

Meanwhile, prior studies \cite{Dulek_SSP_2011,Dulek_ICASSP_2012,NP_TSP} have investigated stochastic signaling and power randomization under the Neyman-Pearson (NP) framework, including the joint design of signaling distributions and detection rules, as well as the convexity properties of detection probability (DP) with respect to transmit power. These studies have established the potential benefits of randomized signaling, under the scenario where the transmitted signal realization is unknown to the receiver and detection is performed based on its statistical distribution. In contrast, radar-like sensing typically assumes that each transmitted waveform realization is known at the sensing receiver \cite{Xiong_TIT,wang_2026_TIT,wang2026paretooptimal}, while the target reflection coefficient remains unknown. This fundamental distinction motivates optimizing the waveform-averaged DP, analogous to the waveform-averaged estimation metrics in \cite{Xiong_TIT,wang_2026_TIT,wang2026paretooptimal}, rather than the detection performance based on a waveform-marginalized likelihood ratio.

Motivated by these considerations, this letter investigates the detection-optimal stochastic waveform for MIMO sensing systems under an average power constraint. Adopting the waveform-averaged DP as the performance metric, we establish a complete analytical characterization of the optimal waveform. Specifically, we prove that the optimal transmit sample correlation matrix necessarily exhibits a unique rank-one spatial structure aligned with the target steering vector, reducing the original matrix-valued functional optimization into a scalar optimization problem with respect to the power-distribution. The optimal power distribution is further derived with closed-form expressions. It is unique, exhibiting either an on-off two-mass-point structure or a single mass point, depending on the false-alarm probability (FAP) and power budget. We also characterize the critical transition power
from which the optimal power distribution transits from  the two-mass-point structure to a single-mass distribution, and how this threshold scales with various system parameters, such as observation length and the dimensions of MIMO channels. Interestingly, we reveal that the detection-optimal waveform retains temporal degrees of freedom that may be exploited for communication without compromising detection optimality.

\section{System Model and Problem Formulation}

Consider a MIMO sensing system equipped with $\Mt$ transmit antennas and $\Mr$ receive antennas. The transmitter emits a probing waveform $\X\in\mathbb{C}^{\Mt\times T}$, where $T$ denotes the number of temporal samples. We aim to detect a target at some nominal location from the following hypothesis testing problem\footnote{In this letter, we use upright symbols to represent random variables, and use italic symbols to represent deterministic quantities or realizations of corresponding random variables.}
\begin{equation}
	\begin{aligned}
		\mathcal H_0:\quad &\Y=\Z,\\
		\mathcal H_1:\quad &\Y=\h\ar\at^\top \X+\Z,
	\end{aligned}
\end{equation}
where $\Y\in\mathbb{C}^{\Mr\times T}$ denotes the received signal, $\h\sim\mathcal{CN}(0,\varh)$ is the unknown reflection coefficient, $\at\in\mathbb C^{\Mt}$ and $\ar \in\mathbb C^{\Mr}$ are the transmit and receive array steering vectors, respectively, and $\Z$ is the additive noise matrix with independent entries distributed as $\mathcal{CN}(0,1)$.
We assume $\|\at\|^2=\Mt$ and $\|\ar\|^2=\Mr$. The receiver is assumed to know the transmitted waveform $\X$, steering vectors $\ar$ and $\at$ associated with the nominal target position, and statistical parameters, but not realizations of $\h$.

Let $\y:=\vec(\Y)$ and $\boldmu(\X):=\vec(\ar\at^\top\X)$. By marginalizing over the unknown reflection coefficient, the received signal distributions under the two hypotheses are
\begin{equation}
	\begin{aligned}
		\mathcal H_0:\quad&
		\y\sim\mathcal{CN}\big(\boldsymbol{0},\boldsymbol{I} \big),\\
		\mathcal H_1:\quad&
		\y\sim\mathcal{CN}
		\big(\boldsymbol{0},\boldsymbol{I}+
		\varh\boldmu(\X)\boldmu^\herm(\X)\big).
	\end{aligned}
	\label{eqn:hypothesis}
\end{equation}
Since the covariance matrices under the two hypotheses differ by a rank-one term, the NP detector can be implemented via matched filtering. Specifically, applying the normalized matched filter to the received signal $\y$ yields a sufficient statistic for the hypothesis test \eqref{eqn:hypothesis}, given as
\begin{equation*}
	\r := \frac{\boldmu^\herm(\X)}{\|\boldmu(\X)\|}\y.
\end{equation*}
Accordingly,
\begin{equation*}
	\begin{aligned}
			\mathcal H_0:\quad&
		\r\sim\mathcal{CN}\big(0,1\big),\\
		\mathcal H_1:\quad&
		\r\sim\mathcal{CN}
		\big(0,1+\varh\|\boldmu(\X)\|^2\big).
	\end{aligned}
\end{equation*}
Under $\mathcal{H}_0$, $|\r|^2\sim\mathrm{Exp}(1)$. Hence, the FAP satisfies $\Pfa=\Pr(|\r|^2\geq \eta \mid\mathcal{H}_0)=\exp(-\eta)$, where $\eta=-\log\Pfa>0$ is the detection threshold. The corresponding likelihood ratio test reduces to the energy detector
\begin{equation*}
	|\r|^2 \mathop{\gtrless}_{\mathcal H_0}^{\mathcal H_1}
	-\log\Pfa.
\end{equation*}
Since $\|\boldmu(\X)\|^2=T\Mr \at^\top\PhiX\at^*$ for $\|\ar\|^2=\Mr$, where $\PhiX:=\X\X^\herm/T\succeq\boldsymbol{0}$ denotes the transmit sample covariance matrix, the resulting DP, conditioned on $\X$ (or $\PhiX$), is
\begin{equation}
	\Pd\mid \PhiX =
	\exp\left(
	\frac{\log \Pfa}
	{1+\varh T\Mr \at^\top
		\PhiX\at^* }
	\right).
	\label{eqn:DP}
\end{equation}
When $\X$ is random, the overall (e.g., expected) target detection performance thus clearly depends upon the statistical property of $\X$, given by
\begin{equation}
	\Pdavg[\PX]:= \mathbb{E}_{\X}\left[ \Pd\mid\PhiX\right] = \int( \Pd\mid\PhiX)\, \mathrm{d}\PX,
	\label{eqn:DPavg}
\end{equation}
where $\PX$ is the probability measure of $\X$. 

\begin{remark}
	It should be noted that \eqref{eqn:DPavg} defines a waveform-averaged detection performance metric, where $\X$ is treated as a random conditioning variable and the conditional DP in \eqref{eqn:DP} is averaged over its distribution $\PX$. This metric is particularly relevant when the transmitted waveform $\X$ is random but known at the receiver for each realization. Similar averaging-based metrics, such as the Miller-Chang-type CRB \cite{Xiong_TIT} and average MMSE \cite{wang_2026_TIT}, have been employed to characterize the ergodic sensing performance contributed by random waveforms.
\end{remark}

Hence, we aim to maximize the average DP $\Pdavg$ through following functional optimization problem
\begin{equation}
	\begin{aligned}
		\max_{\PX}\qquad&
		\Pdavg[\PX]\\
		\mathrm{s.t.}\qquad&
		\mathbb E[\tr(\PhiX)]\le \pt,\ \PhiX\succeq\boldsymbol{0},
	\end{aligned}
	\label{eqn:optimization_problem}
\end{equation}
where $\pt>0$ is the (average) power budget. Our objective is to characterize the optimal transmit distribution to \eqref{eqn:optimization_problem} and its spatial and power-domain structures.
\section{Optimal Transmit Waveform}

We first characterize the spatial structure of the optimal transmit waveform distribution, which enables the original matrix-valued optimization problem in \eqref{eqn:optimization_problem} to be equivalently reduced to a scalar power-distribution optimization.

\begin{theorem}[Unique Optimal Spatial Structure]
	\label{theorem:structure}
	Every optimal transmit distribution for problem \eqref{eqn:optimization_problem} necessarily satisfies
	\begin{equation}
		\PhiX ^\star= \frac{\s}{\Mt} \at^*\at^\top \qquad \mathrm{almost\ surely},
		\label{eqn:opt_structure}
	\end{equation}
	where $\s:=\tr(\PhiX)\geq 0$ is the instantaneous transmit power.
	
	\begin{proof}
		For any $\PhiX\succeq \boldsymbol{0}$, we have 
		\begin{equation*}
			\at^\top \PhiX\at^* \leq \Mt \tr(\PhiX),
		\end{equation*}
		where equality holds if and only if $\PhiX=\tr(\PhiX)\at^*\at^\top/\Mt$. As the DP in \eqref{eqn:DP} is strictly increasing in $\at^\top\PhiX\at^*$, the above rank-one structure maximizes the DP for any given transmit power $\s$, without changing the power constraint. Hence, every optimal distribution must satisfy \eqref{eqn:opt_structure} almost surely. 
	\end{proof}
\end{theorem} 

From Theorem \ref{theorem:structure}, problem \eqref{eqn:optimization_problem} is equivalent to
\begin{equation}
	\begin{aligned}
		\max_{\Ps}\qquad&
		\Pdavg[\Ps] := \mathbb{E}\left[f(\s)\right] = \int f(\s)\, \mathrm{d}\Ps \\
		\mathrm{s.t.}\qquad&
		\mathbb E[\s]\le \pt,
	\end{aligned}
	\label{eqn:power_optimization_problem}
\end{equation}
where 
\begin{equation*}
	f(s) := \exp\left(-\frac{c}{1+\beta s}\right),\qquad s\geq 0,
\end{equation*}
with $c:=-\log\Pfa$ and $\beta:= \varh T\Mt\Mr$ for simplicity. The remaining task is to characterize the optimal scalar power distribution $\Ps$.

\begin{theorem}[Optimal Power Distribution] 
	\label{theorem:opt_distribution}
	The optimal power distribution $\Psopt$ for problem \eqref{eqn:power_optimization_problem} is uniquely characterized as
	\begin{equation}
			\Psopt=
		\begin{cases}
			\delta_{\pt},
			&c\leq 2\ \mathrm{or} \\
			& (c>2\ \mathrm{and}\ \pt\ge \sth)\\[8pt]
			\displaystyle
			\Big(1-\frac{\pt}{\sth}\Big)\delta_0
			+\frac{\pt}{\sth}\delta_{\sth},
			&\mathrm{otherwise},
		\end{cases}
		\label{eqn:opt_power}
	\end{equation}
	where $\delta_{(\cdot)}$ is a Dirac-Delta probability measure, and $\sth$ is the so-called critical transition power threshold, satisfying	
	\begin{equation}
		f'(\sth)=\frac{f(\sth)-f(0)}{\sth}.
		\label{eqn:s0}
	\end{equation}
	The optimal DP corresponding to \eqref{eqn:opt_power} is thus
	\begin{equation*}
		\Pdavg^\star = \begin{cases}
			f(\pt), &c\leq 2\ \mathrm{or} \\
			& (c>2\ \mathrm{and}\ \pt\ge \sth)\\[8pt] 
			\displaystyle
			\Big(1-\frac{\pt}{\sth}\Big) f(0)+ \frac{\pt}{\sth}f(\sth), & \mathrm{otherwise}.
		\end{cases}
	\end{equation*} 
	\begin{proof}
		The first- and second-order derivatives of \(f(s)\) are respectively given by
		\begin{equation*}
			f'(s)=\frac{c\beta f(s)}{(1+\beta s)^2}>0, 
		\end{equation*}
		and
		\begin{equation*}
			f''(s)=
			\frac{c\beta^2 f(s)}{(1+\beta s)^4}
			\left[c-2(1+\beta s)\right].
		\end{equation*}
		
		For $c\leq2$, $f(s)$ is strictly concave on \([0,\infty)\). By Jensen's inequality, we have $\mathbb E[f(\s)] \leq f(\mathbb E[\s]) \leq f(\pt)$, where equality holds if and only if $\s=\pt$ almost surely.
		
		For $c>2$, we have
		\begin{equation*}
			f''(s)=0 \Longleftrightarrow s=(c-2)/2\beta.
		\end{equation*}
		Thus, $f(s)$ is strictly convex on $[0,(c-2)/2\beta)$ and strictly concave on $((c-2)/2\beta,\infty)$. Further define $g(s):=sf'(s)-f(s)+f(0)$. Since $g'(s)=sf''(s)$, $g(s)$ is strictly increasing on $(0,(c-2)/2\beta)$ and strictly decreasing on $((c-2)/2\beta,\infty)$. Moreover, $g(0)=0$ and $\lim_{s\to\infty}g(s)=f(0)-1<0$. Therefore, there exists some unique $\sth>(c-2)/2\beta $ satisfying $g(\sth)=0$, which yields \eqref{eqn:s0}. The upper concave envelope of $f(s)$ is
		\begin{equation*}
			\widehat f(s)=
			\begin{cases}
				\displaystyle
				f(0)+\frac{f(\sth)-f(0)}{\sth}s,
				&0\le s<\sth \\[8pt]
				f(s),&s\ge \sth.
			\end{cases}
		\end{equation*}
		
		Consequently, $\mathbb E[f(\s)] \leq \mathbb E[\widehat f(\s)] \leq \widehat{f}(\mathbb{E}[\s]) \leq \widehat f(\pt)$. For $0<\pt<\sth$, equality holds if and only if $\s$ is supported on $\{0,\sth\}$ with mean $\pt$, yielding the unique two-mass-point distribution in \eqref{eqn:opt_power}. For $\pt\geq \sth$, equality holds if and only if $\s=\pt$ almost surely. This completes the proof. 
	\end{proof}
\end{theorem}

Interestingly, when $\pt<s_0$, the optimal on–off distribution can be interpreted as a time-sharing strategy: the transmitter remains silent with probability $1-\pt/s_0$ and transmits at a larger power $s_0$ with probability $\pt/s_0$. This allows the transmitter to concentrate its limited power into fewer, higher-power transmissions, achieving a higher average DP than deterministic transmission at power $\pt$.

\begin{remark}
	By Theorem \ref{theorem:structure} and \ref{theorem:opt_distribution}, the optimal covariance matrix \eqref{eqn:opt_structure} can be realized by a rank-one waveform matrix for any $T\ge1$, i.e., 
	\begin{equation}
		\X^\star = \sqrt{\frac{T\s^\star}{\Mt}}\,\at^*\ud^\herm,\quad \ud\in\mathbb{C}^{T} \mathrm{\ with\ } \|\ud\|=1,
	\end{equation}
	where $\s^\star\sim\Psopt$. In addition, the temporal direction $\ud$ can be arbitrarily chosen from the complex unit sphere $\mathbb S_{\mathbb C}^{T-1}:=\{\ud\in\mathbb C^T:\|\ud\|=1\}$ without affecting the optimal detection performance. This degree of freedom can be exploited to convey more communication information, when $\X$ is used as an ISAC waveform. For example, under an isotropic Gaussian communication channel, the output differential entropy (hence, the mutual information) is maximized by transmitting
	\begin{equation}
		\X^\star = \sqrt{\frac{T\s^\star}{\Mt}}\,\at^*(\u^\star)^\herm,\quad \u^\star\sim \operatorname{Unif} (\mathbb S_{\mathbb C}^{T-1}),
	\end{equation}
	i.e., $\u^\star$ follows Haar-uniform distribution over $\mathbb S_{\mathbb C}^{T-1}$ \cite{wang2026paretooptimal}.  	
\end{remark}

\begin{remark}
	\label{remark:s0}
	Let $x_0:=\beta \sth$. The defining equation \eqref{eqn:s0} can be equivalently expressed as
	\begin{equation}
		\frac{cx_0}{(1+x_0)^2} = 1-\exp\left(-\frac{cx_0}{1+x_0}\right),
		\label{eqn:x0}
	\end{equation}
	which shows that $x_0$ depends only on the prescribed FAP $\Pfa$ through $c=-\log\Pfa$. Thus, the critical transition power threshold $\sth$ satisfies
	\begin{equation*}
		\sth=\frac{x_0(c)}{\beta} = \frac{x_0(c)}{T \Mt\Mr\varh}.
	\end{equation*}
	Hence, the critical power decreases inversely with the number of temporal samples and the product of transmit and receive antenna numbers. Consequently, increasing $T$, $\Mt$, or $\Mr$ reduces the power budget required for deterministic transmission $\delta_{\pt}$ to become optimal.
\end{remark}

\section{Numerical Results}

In this section, numerical results are presented to illustrate the optimal transmit power distribution and the resulting detection performance. Unless otherwise specified, we consider a MIMO sensing system with $\Mt=\Mr=4$ \cite{wang2025device}, $T=16$, and $\varh=0.01$.

\begin{figure}[t]
	\centering
	\includegraphics[scale=1]{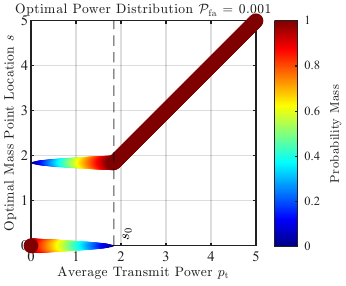}
	\caption{Optimal power distribution $\Psopt$ vs. power $\pt$ for $\Pfa=10^{-3}$. Both color and size indicate probability.}
	\label{fig:Opt_distribution}
\end{figure}

The evolution of the optimal power distribution $\Psopt$ with the average transmit power budget $\pt$ is illustrated in Fig. \ref{fig:Opt_distribution}. As predicted by Theorem \ref{theorem:opt_distribution}, the optimal distribution consists of two mass points at $\s=0$ and $\s=\sth\approx1.843$ when $\pt<\sth$, with their probability masses varying linearly with $\pt$. Once $\pt\geq \sth$, the distribution reduces to a single mass point at $\s=\pt$, corresponding to deterministic transmission.

\begin{figure}[t]
	\centering
	\includegraphics[scale=1]{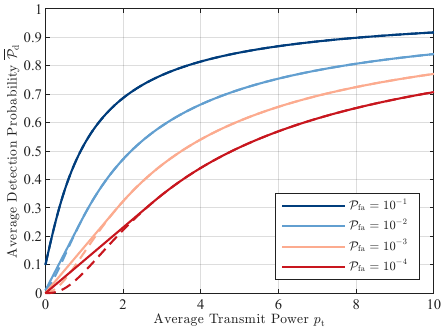}
	\caption{Average DP $\Pdavg$ vs. power $\pt$ for various $\Pfa$. Solid curves correspond to optimal distribution $\Psopt$ in \eqref{eqn:opt_power} while dashed curves represent DP achieved through conventional deterministic power $\delta_{\pt}$-transmission.}
	\label{fig:Pd_vs_pt}
\end{figure}

In Fig. \ref{fig:Pd_vs_pt}, the average DP $\Pdavg$, achieved by the optimal stochastic waveform distribution $\Psopt$, and the DP from conventional deterministic transmission $\delta_{\pt}$ under different FAPs $\Pfa$ are compared. The optimal distribution strictly outperforms deterministic transmission when $\pt<\sth$, with more pronounced gains under stringent false-alarm constraints. As $\pt$ increases beyond $\sth$, the two schemes achieve identical detection performance, since deterministic transmission itself becomes optimal.

\begin{figure}[t]
	\centering
	\includegraphics[scale=1]{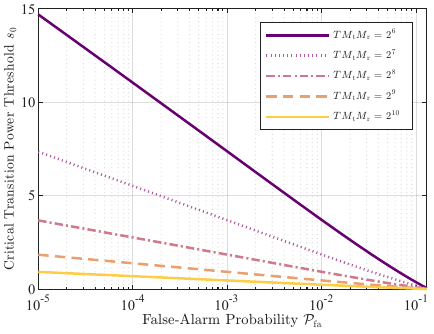}
	\caption{Critical transition power threshold $\sth$ vs.  $\Pfa$ for various product values of $T\Mt\Mr$.}
	\label{fig:s0_vs_Pfa}
\end{figure}

The critical transition power threshold $\sth$ versus $\Pfa$ for different values of $T\Mt\Mr$ is plotted in Fig. \ref{fig:s0_vs_Pfa}. Note that the critical threshold $\sth$ exists only for $\Pfa<\exp(-2)$; otherwise, deterministic transmission is always optimal, regardless of the power budget. The threshold increases as $\Pfa$ decreases, indicating that stricter false-alarm requirements favor stochastic transmission over a wider power range. Moreover, increasing $(T\Mt\Mr)$ reduces $\sth$ proportionally, consistent with Remark \ref{remark:s0}. The approximately linear behavior with respect to the logarithmic FAP is also consistent with the low-$\Pfa$ asymptotic relation. Specifically, as $\Pfa\to0$, the unique positive solution in \eqref{eqn:x0} satisfies $x_0=-\log \Pfa-2+o(1)$, yielding
\begin{equation*}
	\sth=
	\frac{-\log \Pfa-2+o(1)}
	{T\Mt\Mr\varh},
	\quad \Pfa\to0.
\end{equation*}
This reveals that the critical power grows asymptotically linearly with $-\log \Pfa$, explaining the nearly straight curves in Fig. \ref{fig:s0_vs_Pfa} under a logarithmic horizontal scale.

\section{Conclusion}
This letter investigated the optimal stochastic transmit waveform for MIMO target detection under an average power constraint. By maximizing the waveform-averaged detection probability, we established a complete analytical characterization of the detection-optimal waveform. Specifically, the optimal transmit sample covariance matrix was shown to possess a unique rank-one spatial structure aligned with the target steering vector, while the optimal power distribution exhibits either an on-off two-mass-point structure or a single mass point, depending on the false-alarm probability and power budget. The critical transition power was further characterized, revealing its inverse scaling with the observation length, the average channel gain and the MIMO dimensions. These results provide fundamental insights into detection-optimal stochastic waveform design and its potential integration with communication functionalities.

\balance
\bibliographystyle{IEEEtran}
\bibliography{ref}
\begin{IEEEbiographynophoto}{Zi-Jie Wang}
	(Member, IEEE) received the Bachelor's degree in electronic and computer engineering from Shanghai Jiao Tong University, Shanghai, China, in 2020, the Master's degree in electronic engineering (signal processing) from Nanyang Technological University, Singapore, in 2022, and the joint Ph.D. degree in information and communications engineering from Shanghai Jiao Tong University and the National University of Singapore, Singapore, in 2026. 
	Dr. Wang's research spans a broad range in signal processing and information theory, with their applications in wireless sensing, communications, and integrated sensing and communications (ISAC) systems. His research works have been published in \textsc{IEEE Transactions on Information Theory}, \textsc{IEEE Journal on Selected Areas in Communications}, etc.
\end{IEEEbiographynophoto}

\end{document}